%% file: main_mre.tex
\documentclass[
 reprint,
 amsmath,amssymb,
 aip,
 floatfix,
]{revtex4-2}
\usepackage{tikz}
\usepackage{xcolor}
\usepackage{graphicx}
\usepackage{dcolumn}
\usepackage{bm}
\usepackage{overpic}
\usepackage[
    colorlinks=true,
    linkcolor=black,
    citecolor=black,
    urlcolor=blue
]{hyperref}
\definecolor{markred}{RGB}{180,20,20}
\definecolor{markblue}{RGB}{10,50,150}

\begin{document}

\title{All-optical control of betatron radiation and electron dynamics with a weak Laguerre–Gaussian pulse in laser wakefield acceleration}

\author{Qiaokai Chen}
\affiliation{School of Physical Sciences, University of Science and Technology of China, Hefei 230026, Anhui, China}
\affiliation{State Key Laboratory of High Field Laser Physics and CAS Center for Excellence in Ultra-intense Laser Science, Shanghai Institute of Optics and Fine Mechanics (SIOM), Chinese Academy of Sciences (CAS), Shanghai 201800, China}

\author{Jia Wang}
\email[Corresponding author: ]{wangjia@siom.ac.cn}
\affiliation{State Key Laboratory of High Field Laser Physics and CAS Center for Excellence in Ultra-intense Laser Science, Shanghai Institute of Optics and Fine Mechanics (SIOM), Chinese Academy of Sciences (CAS), Shanghai 201800, China}

\author{Song Li}
\email[Corresponding author: ]{lisong@siom.ac.cn}
\affiliation{State Key Laboratory of High Field Laser Physics and CAS Center for Excellence in Ultra-intense Laser Science, Shanghai Institute of Optics and Fine Mechanics (SIOM), Chinese Academy of Sciences (CAS), Shanghai 201800, China}

\author{Gaojie Zeng}
\author{Hai Jiang}
\author{Kangnan Jiang}
\author{Hao Wang}
\affiliation{State Key Laboratory of High Field Laser Physics and CAS Center for Excellence in Ultra-intense Laser Science, Shanghai Institute of Optics and Fine Mechanics (SIOM), Chinese Academy of Sciences (CAS), Shanghai 201800, China}

\author{Shixia Luan}
\affiliation{School of Electronic and Information Engineering, Ningbo University of Technology, Ningbo 315211, Zhejiang, China}

\author{Ke Feng}
\author{Wentao Wang}
\email[Corresponding author: ]{wwt1980@siom.ac.cn}
\affiliation{State Key Laboratory of High Field Laser Physics and CAS Center for Excellence in Ultra-intense Laser Science, Shanghai Institute of Optics and Fine Mechanics (SIOM), Chinese Academy of Sciences (CAS), Shanghai 201800, China}

\begin{abstract}
Controlling transverse wakefields and electron dynamics is essential for tailoring betatron radiation in laser wakefield acceleration.
Using quasi-three-dimensional particle-in-cell simulations, we investigate the coherent superposition of a weak Laguerre--Gaussian (LG) pulse and an intense Gaussian driver that accounts for more than $99\%$ of the sum of the individual peak intensities.
The resulting transverse intensity asymmetry drives directional plasma-bubble drift, promoting off-axis electron injection and larger betatron oscillations.
The drift can enhance the photon yield and total radiated energy by factors of 1.51 and 2.74, respectively, while nearly doubling the critical photon energy relative to the pure-Gaussian case.
And rotating the LG field enables directional control of the betatron radiation angular distribution.
In the presence of net optical OAM, the transverse intensity pattern rotates during propagation. When directional bubble drift is suppressed for $m>1$, this rotation is accompanied by azimuthal modulation of the transverse electron momenta and the formation of intertwined electron beamlets.
These results suggest an all-optical approach to tailoring electron-beam structure and betatron radiation from compact X-ray sources.
\end{abstract}

\maketitle
\section{Introduction}

Laser wakefield acceleration (LWFA) uses the large accelerating fields sustained by plasma waves to produce relativistic electron beams over much shorter distances than conventional radio-frequency accelerators~\cite{TTajimaPRL1979,EsareyRMP2009,LeemansNature2006,LuPRSTAB2007,RoadmapNJP2021}.
In LWFA, ultrashort X-ray pulses can be generated through the betatron oscillations of accelerated electrons~\cite{SchlenvoigtNatPhys2008,KneipNatPhys2010,FourmauxNJP2011,AlbertPOP2023}.
These sources have been used for high-resolution X-ray phase-contrast imaging~\cite{FanMRE2026}.
The properties of this radiation, including its photon yield, spectrum, divergence, and angular distribution, depend strongly on the trajectories of the electrons and can therefore provide information about the electron phase space and wake evolution~\cite{CipicciaNatPhys2011,MaPOP2014,KneipPRSTAB2012,CurcioPRAB2017}. 
Controlling electron injection and subsequent transverse motion is consequently important for tailoring betatron radiation. 
However, wakefields driven by conventional Gaussian laser pulses are approximately axisymmetric, which limits direct optical control over the preferred direction and amplitude of electron oscillations.

Structured laser fields provide additional degrees of freedom for controlling laser-plasma interactions~\cite{RubinszteinDunlopJO2017,ChaiPRB2026}. 
Among structured laser fields, helical Laguerre--Gaussian (LG) modes exhibit annular transverse intensity distributions and carry orbital angular momentum (OAM)~\cite{AllenPRA1992,YaoAOP2011}.
Their interactions with plasma have been investigated in contexts including charged-particle acceleration, plasma-channel formation, electron-beam shaping, and structured radiation generation~\cite{MendoncaPOP2014,ZhangPOP2016,ZhangJAP2016,WangSciRep2015,VieiraPRL2018,MartinsSciRep2019,ShiSCPMA2024}. 
In a single helical LG mode, however, the transverse field morphology and nonzero optical OAM are intrinsically intertwined. 
It is therefore useful to construct a beam configuration in which the transverse intensity structure can be varied independently of the net OAM. 

\begin{figure*}[!htbp]
	\centering
	\begin{overpic}[width=169.8mm]{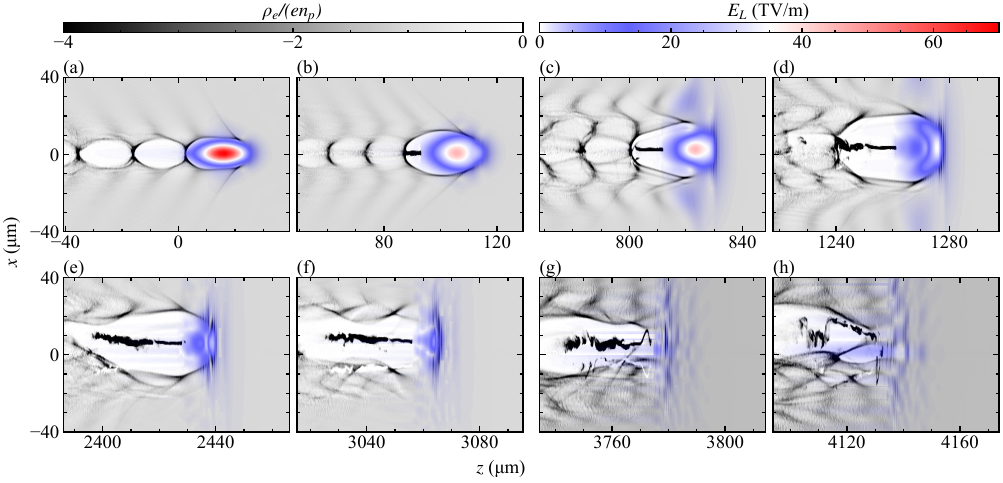}
	\end{overpic}
	
	\caption{\label{fig:G_LGp=0m=1_snap} Snapshots of the laser and wakefield evolution driven by the superposed Gaussian and LG pulses. The Gaussian driver has $a_{0,G}=15$, whereas the weak LG pulse with $\sigma_y=+1$, $p=0$, and $m=1$ has $a_{0,LG}=1$. Both pulses have $w_0=6~\mathrm{\mu m}$, $z_f=0$, and $\tau=25.5~\mathrm{fs}$. The plasma electron density features a rising‑edge ramp followed by a uniform plateau at $n_p=6\times10^{18}~\mathrm{cm^{-3}}$. Here, $\rho_e$ denotes the plasma-electron charge density and $E_L$ denotes the superposed laser field.
	}
\end{figure*}  

Previous studies have investigated wakefields driven by individual LG pulses~\cite{MendoncaPOP2014,ZhangPOP2016,ZhangJAP2016} and by superposed modes that generate rotating or twisted wakefields~\cite{VieiraPRL2018,MartinsSciRep2019}.
Phase-matched laser modes have also been proposed to control transverse wakefields in parabolic plasma channels in the quasilinear regime~\cite{DjordjevicPOP2019}.
Here, we investigate a hybrid scheme in which a weak LG pulse is coherently superposed with an intense Gaussian driver in the nonlinear bubble regime.
The interference between the two pulses introduces a controllable transverse asymmetry into the driving field and the resulting plasma wakefield. 
We examine how this asymmetry determines the transverse drift of the plasma bubble, modifies electron injection and oscillation, and affects the resulting betatron radiation. 
By varying the radial index $p$, azimuthal index $m$, and azimuthal orientation $\theta_0$ of the LG component, we identify the relation between the transverse intensity asymmetry and the direction of the bubble drift.
We further compare a zero-net‑OAM configuration with an azimuthal factor $\sqrt{2}\cos(m\theta)$, generated by superposing modes of opposite topological charges, and a helical LG configuration proportional to $e^{-im\theta}$ carrying nonzero optical OAM. 
This comparison indicates that directional bubble drift is primarily associated with the transverse intensity asymmetry and does not require net optical OAM, while revealing distinct transverse electron dynamics in the two configurations.

\section{Simulation setup and bubble drift}

The weak LG component used in the zero-net-OAM configuration is constructed by coherently superposing the helical $\mathrm{LG}_p^m$ and $\mathrm{LG}_p^{-m}$ modes and can be written as
\begin{equation} \label{eq:LG}
  \begin{aligned}
 &\tilde{\boldsymbol{E}}_{\mathrm{LG}}(\theta,r,z,t) 
 ={} \frac{a_0m_ec^2k_0}{e}
  \sqrt{\frac{p!}{(p+|m|)!}}\frac{w_0}{w(z)} \\
 &\quad \times \left(\frac{\sqrt{2}r}{w(z)}\right)^{|m|}
 L_p^{|m|}\left(\frac{2r^2}{w^2(z)}\right) \\
 &\quad \times \exp\left(-\frac{r^2}{w^2(z)}\right)
 \exp\left(-\frac{(z-z_0-ct)^2}{c^2\tau^2}\right) \\
 &\quad \times \exp\left[
 \frac{ik_0r^2(z-z_f)}{2\left((z-z_f)^2+z_R^2\right)}
 \right] \\
 &\quad \times \exp\left\{i\left[
 k_0(z-z_0-ct)-(2p+|m|+1)\psi(z)
 \right]\right\} \\
 &\quad \times \sqrt{2}\cos\left[m(\theta-\theta_0)\right] \times \frac{\boldsymbol{{e}}_x+i\sigma_y\boldsymbol{{e}}_y}{\sqrt{2}}.
  \end{aligned}
\end{equation}

Here, $a_0$ is the normalized laser amplitude, $m_e$ is the electron mass, $c$ is the speed of light, $e$ is the elementary charge, and $k_0=2\pi/\lambda_0$ is the laser wavenumber. 
The pulse is initially centered at $z_0$. $L_{p}^{|m|}\left(\dfrac{2r^{2}}{w^{2}(z)}\right)$ denotes the generalized Laguerre polynomial, $p$ is the radial index, and $m$ is the azimuthal index. 
The spot size is $w(z)=w_0\sqrt{1+[(z-z_f)/z_R]^2}$, where $w_0$ is the waist at the focal plane $z_f$ and $z_R=\pi w_0^2/\lambda_0$ is the Rayleigh length. 
Here, $\tau$ denotes the $1/e^2$ temporal half-width of the laser intensity envelope, while $\psi(z)=\arctan[(z-z_f)/z_R]$ is the Gouy phase. 
The azimuthal factor $\sqrt{2}\cos[m(\theta-\theta_0)]$ results from the coherent superposition of modes proportional to $\exp[\pm im(\theta-\theta_0)]$, where $\theta$ is the azimuthal coordinate measured from the positive $x$ axis and $\theta_0$ specifies the orientation of the transverse field pattern~\cite{AllenPRA1992,YaoAOP2011}. 
The parameter $\sigma_y=+1$ ($-1$) denotes right-handed (left-handed) circular polarization, whereas $\sigma_y=0$ denotes linear polarization.

The laser-plasma interaction is simulated using the open-source quasi-cylindrical particle-in-cell code FBPIC~\cite{LeheCPC2016}. 
Unless otherwise stated, the $y$-polarized Gaussian driver has a normalized amplitude $a_{0,G}=15$, whereas the weak right-circularly polarized LG pulse has $a_{0,LG}=1$.
The two pulses are initially coaxial and temporally synchronized, with zero relative carrier-envelope phase. 
Both have a central wavelength of $\lambda_0=800~\mathrm{nm}$, a waist of $w_0=6~\mathrm{\mu m}$, a duration of $\tau=25.5~\mathrm{fs}$, and a focal position of $z_f=0$.
Under these conditions, the Gaussian driver accounts for more than 99\% of the sum of the individual peak intensities of the two pulses.
The plasma density increases as $n_e(z)=n_p\exp(-z^2/L_s^2)$ from $z=-500~\mathrm{\mu m}$ to the vacuum focal plane at $z=0$, where $L_s=200~\mathrm{\mu m}$. An $8~\mathrm{mm}$-long uniform plateau at $n_p=6\times10^{18}~\mathrm{cm^{-3}}$ is followed by a Gaussian downramp of the same characteristic width.
The simulation window spans $100~\mathrm{\mu m}$ and $80~\mathrm{\mu m}$ in the radial and longitudinal directions, respectively, and contains 256 and 2048 cells. The number of retained azimuthal modes is $N_m=m+2$, and the numbers of macroparticles per cell in the $(z,r,\theta)$ directions are $(2,2,2N_m)$.

The snapshots in Fig.~\ref{fig:G_LGp=0m=1_snap} for the $p=0$, $m=1$ LG mode reveal distinctive electron-injection dynamics dominated by nonlinear laser propagation.
Self-injection is sensitive to the evolution of the plasma bubble and to the crossing of the trapping threshold~\cite{KalmykovPRL2009,BenedettiPRSTAB2012,BourgeoisNatCommun2013,ShawPRL2018}.
After the laser passes through the focal plane, self-defocusing of the Gaussian driver triggers electron injection into the wakefield~\cite{WangPRAB2023}, producing an electron bunch with a total charge of $1.6~\mathrm{nC}$.
As the laser propagates further, self-steepening becomes increasingly important and leads to multiple injection events.
The total injected charge from both stages exceeds $7~\mathrm{nC}$.
Meanwhile, the plasma bubble exhibits a persistent transverse drift along $+x$.
Similar sensitivity of electron or wake trajectories to transverse laser--plasma asymmetries has been reported in optical-steering and asymmetric-wakefield studies~\cite{PoppPRL2010,ZhuOptExpress2020,MittelbergerPRE2019,FerriPRAB2018,WangSciRep2022}. 
Here, coherent superposition of the Gaussian and LG fields breaks the transverse centrosymmetry of the driving intensity distribution, introducing a dipole-like asymmetry that drives the directional bubble drift.

\section{Analysis and simulation validation}
To clarify the origin of the transverse asymmetry, we first consider $\theta_0=0$. The transverse electric fields of the $y$-polarized Gaussian pulse and the circularly polarized LG pulse can then be written as
$
	\tilde{\boldsymbol{E}}_{\mathrm{G}}
	=
	E_{\mathrm{g}}
	e^{i\phi_{\mathrm{G}}}
	\boldsymbol{e}_y 
$ 
and 
$
	\tilde{\boldsymbol{E}}_{\mathrm{LG}}
	=
	E_{\mathrm{lg}}
	\sqrt{2}\cos(m\theta)
	e^{i\phi_{\mathrm{LG}}}
	\frac{\boldsymbol{{e}}_x+i\sigma_y\boldsymbol{{e}}_y}{\sqrt{2}}.
$
The intensity of the superposed field is determined by
\begin{equation}
	\begin{aligned}
		\left|
		\tilde{\boldsymbol{E}}_{\mathrm{total}}
		\right|^2
		={}&
		\left|
		\tilde{\boldsymbol{E}}_{\mathrm{G}}
		\right|^2
		+
		\left|
		\tilde{\boldsymbol{E}}_{\mathrm{LG}}
		\right|^2
		+
		2\operatorname{Re}
		\left(
		\tilde{\boldsymbol{E}}_{\mathrm{G}}^*
		\cdot
		\tilde{\boldsymbol{E}}_{\mathrm{LG}}
		\right)
		\\
		={}&
		E_{\mathrm{g}}^2
		+
		E_{\mathrm{lg}}^2
		+
		E_{\mathrm{lg}}^2
		\cos(2m\theta)
		\\
		&{}
		+
		2E_{\mathrm{g}}E_{\mathrm{lg}}
		\cos(m\theta)
		\cos\delta_\phi.
	\end{aligned}
	\label{eq:vector_interference}
\end{equation}
Neglecting nonlinear plasma-induced phase shifts, the relative phase is approximated using the vacuum Gouy phase~\cite{AllenPRA1992,BaumannOE2009} as
\begin{equation}
	\delta_\phi
	=
	\frac{\pi}{2}\sigma_y
	-
	(2p+|m|)\arctan\left(\frac{z-z_f}{z_R}\right).
	\label{eq:effective_phase_full}
\end{equation}
The term $\frac{\pi}{2}\sigma_y$ originates from the
polarization overlap between the $y$-polarized Gaussian
pulse and the circularly polarized LG pulse, whereas the second term corresponds to the mode-dependent Gouy phase shift difference originating from the propagation of the high-order LG laser mode.
As the laser propagates from the focal plane into the far field, the Gouy-phase contribution to the relative phase gradually approaches its asymptotic value. At the focal plane, $z=z_f$ and
$\arctan[(z-z_f)/z_R]=0$, whereas in the far-field limit,
$z-z_f\gg z_R$ and
$\arctan[(z-z_f)/z_R]\simeq\pi/2$.
Accordingly, the relative phase given by Eq.~(\ref{eq:effective_phase_full}) evolves from
\begin{equation}
	\delta_{\phi}(z_f)
	=
	\frac{\pi}{2}\sigma_y
\end{equation}
to the asymptotic value
\begin{equation}
	\delta_{\phi}(z\gg z_f+z_R)
	\simeq
	\frac{\pi}{2}
	\left(
	\sigma_y-2p-|m|
	\right).
\end{equation}
The interference term
$2E_{\mathrm{g}}E_{\mathrm{lg}}
\cos(m\theta)\cos\delta_{\phi}$
in Eq.~(\ref{eq:vector_interference}) introduces an azimuthally asymmetric contribution to the transverse intensity distribution of the superposed laser field. For the normalized amplitudes used here ($a_{0,\mathrm{G}}=15$ and $a_{0,\mathrm{LG}}=1$), the interference prefactor $2E_{\mathrm{g}}E_{\mathrm{lg}}$ is much larger than the prefactor $E_{\mathrm{lg}}^2$ of the azimuthally varying LG self-term in the beam overlap region. The interference term therefore dominates the azimuthal intensity modulation when $\lvert\cos\delta_\phi\rvert$ is appreciable. For the LG component with $p=0$, $m=1$, and $\sigma_y=+1$, the relative phase equals $\pi/2$ at the focal plane and gradually approaches zero in the far field. 
Consequently, the phase-dependent factor $\cos\delta_\phi$ increases from zero at the focal plane toward unity in the far-field limit.
The interference term is therefore proportional to $\cos\theta$, producing constructive interference along $+x$ and destructive interference along $-x$. 
This dipole-like intensity asymmetry accounts for the observed $+x$ displacement of the plasma bubble.
For $m=1,\sigma_y=+1$, the sign of the asymptotic interference amplitude depends on the parity of $p$. 
Consequently, changing the parity of $p$ reverses the sign of the near-axis dipole-like interference term, consistent with the reversal of the bubble-drift direction observed in the simulations.

\begin{figure}[!htbp]
	\centering
	\begin{overpic}[width=85mm]{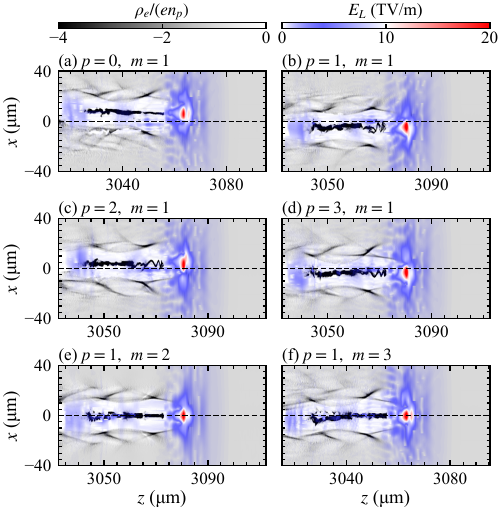}
	\end{overpic}
	\caption{\label{fig:compare_electrons_drift}
		Mode-dependent transverse drift of the plasma bubble and injected electrons. (a)--(d) Wakefield snapshots for LG modes with $p=0, 1, 2, 3$ and $m=1$, which exhibit distinct drift directions. (e) and (f) Directional drift is suppressed for the LG components with $p=1$ and $m=2,3$.
	}
\end{figure}  

Figure~\ref{fig:compare_electrons_drift} compares the transverse drift of injected electrons for different LG modes.
The Rayleigh length is $z_R=\pi w_0^2/\lambda_0\simeq141~\mathrm{\mu m}$. The snapshots are taken at $z\simeq3.0~\mathrm{mm}\simeq21z_R$, where the Gouy phase has approached its asymptotic value.
Consistent with the model, Figs.~\ref{fig:compare_electrons_drift}(a)--(d) show that the laser field and plasma bubble shift toward $+x$ for $p=0$ and $2$ and toward $-x$ for $p=1$ and $3$.
Meanwhile, the laser centroid progressively shifts during propagation, exhibiting a transverse displacement comparable in direction and magnitude to those of the plasma bubble and the injected electron bunch.

The interference between the Gaussian and LG pulses introduces an azimuthal modulation of the laser intensity through the term $2E_{\mathrm{g}}E_{\mathrm{lg}}\cos(m\theta)\cos\delta_\phi$, thereby modulating the ponderomotive potential.
For $m=1$, this modulation has a dipolar component that can drive an asymmetric transverse plasma response and promote wakefield drift. 
For $m=2$ or $m=3$, the leading modulation is quadrupolar or hexapolar  and lacks a dipolar component under ideal symmetry conditions, favoring transverse deformation rather than a displacement of the wakefield axis. 
This symmetry-based interpretation is consistent with the suppression of drift observed in Figs.~\ref{fig:compare_electrons_drift}(e) and (f).

\section{Betatron radiation associated with bubble drift}

The superposition of the weak LG pulse and the intense Gaussian driver produces an asymmetric transverse intensity distribution whose orientation is set by $\theta_0$. 
In the simulations, this asymmetry shifts the bubble and the injection region off axis. 
The trapped electrons undergo large-amplitude oscillations about the moving bubble axis under the action of the wake focusing fields, resulting in enhanced transverse acceleration and betatron radiation.

\begin{figure}[!htbp]
	\centering
	\begin{overpic}[width=85mm]{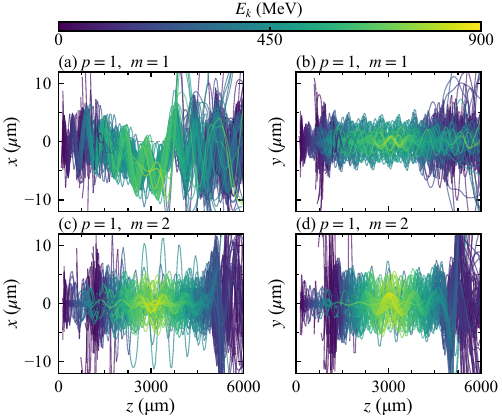}
	\end{overpic}
	\caption{\label{fig:p=1m=1m=2_track} Electron trajectories projected onto the $x$--$z$ and $y$--$z$ planes for (a),(b) $p=1$, $m=1$ and (c),(d) $p=1$, $m=2$. The trajectory color represents the electron kinetic energy, $E_k$.}
\end{figure}

For the $p=1$, $m=1$ LG mode, Figs.~\ref{fig:p=1m=1m=2_track}(a) and (b) show that the injected electrons are displaced mainly along $-x$ and subsequently undergo large-amplitude transverse oscillations as they are refocused by the wake. 
These oscillations are the main source of synchrotron-like betatron radiation in the bubble regime~\cite{SchlenvoigtNatPhys2008,PhuocPOP2007,CipicciaNatPhys2011,PhuocPOP2008,CordePRL2011}. 
By contrast, the $m=2$ interference pattern has a higher-order multipolar structure with a strongly suppressed net dipole component. The trajectories in Figs.~\ref{fig:p=1m=1m=2_track}(c) and (d) therefore exhibit a weaker directional displacement and a more symmetric transverse response.

\begin{figure}[!htbp]
	\centering
	\begin{overpic}[width=85mm]{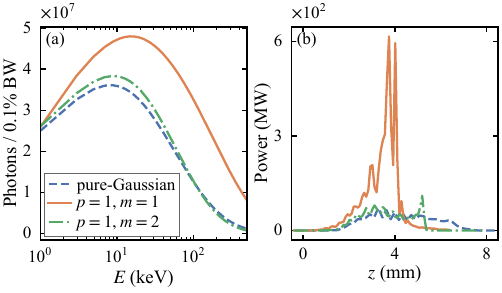}
	\end{overpic}
	\caption{\label{fig:power_spectrum_vs_t} (a) Betatron photon-energy spectra and (b) instantaneous radiation power for the drift-free pure-Gaussian configuration, the drifting $p=1$, $m=1$ configuration, and the drift-suppressed $p=1$, $m=2$ configuration. }
\end{figure}

These differences in electron motion are reflected in the betatron radiation. Figures~\ref{fig:power_spectrum_vs_t}(a) and (b) compare the photon-energy spectra and instantaneous radiation power for the pure-Gaussian (drift-free), $p=1,\,m=1$ (drifting), and $p=1,\,m=2$ (drift-suppressed) configurations. 
The betatron radiation is calculated on the fly using the classical synchrotron-radiation module implemented in FBPIC. In the ultrarelativistic strong-wiggler regime, $\gamma\gg1$ and $K\gg1$, the instantaneous radiated power of each electron is evaluated using the relativistic Larmor--Li\'enard formula~\cite{CordeRMP2013},
\begin{equation}
	P_{\mathrm{rad}}
	=
	\frac{e^2\gamma^6}{6\pi\epsilon_0 c}
	\left[
	\left|\dot{\boldsymbol{\beta}}\right|^2
	-
	\left|
	\boldsymbol{\beta}\times\dot{\boldsymbol{\beta}}
	\right|^2
	\right],
\end{equation}
where $\boldsymbol{\beta}=\mathbf{v}/c$. The corresponding critical frequency is
\begin{equation}
	\omega_c
	=
	\frac{3}{2}\gamma^3\frac{c}{\rho},
\end{equation}
where $\rho$ is the instantaneous curvature radius of the electron trajectory. The energy emitted during a time step $\Delta t$ is distributed according to the standard synchrotron spectrum~\cite{CordeRMP2013},
\begin{equation}
	\frac{\mathrm{d}\mathcal{E}_{\mathrm{rad}}}
	{\mathrm{d}(\hbar\omega)}
	=
	\frac{P_{\mathrm{rad}}\Delta t}
	{\hbar\omega_c}
	S\left(\frac{\omega}{\omega_c}\right),
\end{equation}
with
\begin{equation}
	S(\xi)
	=
	\frac{9\sqrt{3}}{8\pi}
	\xi
	\int_{\xi}^{\infty}
	K_{5/3}(x)\,\mathrm{d}x.
\end{equation}

The photon spectrum is obtained by integrating the spectral-angular distribution over $\theta_x,\theta_y\in[-100,100]~\mathrm{mrad}$ and converting the radiated energy into photon numbers per 0.1\% bandwidth. The critical photon energy is defined as the photon energy that divides the radiated energy in the $1$--$500~\mathrm{keV}$ range into two equal parts.
At a propagation distance of approximately $6.35~\mathrm{mm}$, the photon yield integrated over $1$--$500~\mathrm{keV}$ reaches $2.24\times10^{11}$ for $p=1,\,m=1$, with a critical photon energy of $144~\mathrm{keV}$.
The corresponding values are $1.56\times10^{11}$ and $66~\mathrm{keV}$ for $p=1,\,m=2$, and $1.48\times10^{11}$ and $75~\mathrm{keV}$ for the pure-Gaussian case.
Relative to the pure-Gaussian case, the $p=1,\,m=1$ configuration increases the cumulative radiated energy and photon yield by factors of 2.74 and 1.51, respectively.
Its mean radiation power is enhanced by a factor of 4.65 over the strong-radiation window $z=3.5$--$4.8~\mathrm{mm}$.
By comparison, the pure-Gaussian and $p=1,\,m=2$ cases exhibit similar photon yields and critical photon energies. 
The stronger radiation in the $m=1$ configuration is associated with off-axis injection and larger transverse oscillation amplitudes accompanying the drift, consistent with previous studies showing that controlled asymmetry or density tailoring can enhance and tune betatron radiation~\cite{FerriPRAB2018,WangSciRep2022,KozlovaPRX2020,PhuocPOP2008}.
Tilted-shock experiments have also reported correlations between electron trajectory parameters and betatron X-ray properties~\cite{LevineMRE2026}.
\begin{figure}[!htbp]
	\centering
	\begin{overpic}[width=85mm]{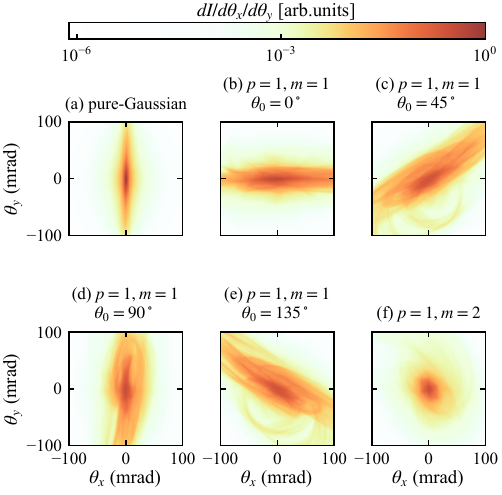}
	\end{overpic}
	\caption{\label{fig:angular_distributions} Angular distributions of betatron radiation in LWFA driven by different Gaussian--LG configurations. (a) Pure-Gaussian case, showing no appreciable directional drift. (b)--(e) Cases with a $p=1$, $m=1$ LG component at orientation angles $\theta_0=0^\circ$, $45^\circ$, $90^\circ$, and $135^\circ$, respectively, showing the rotation of the principal axis of the radiation angular distribution with the LG orientation. (f) Case with a $p=1$, $m=2$ LG component, for which the net directional drift is suppressed. The angular distributions are obtained by integrating the spectral-angular distributions over photon energy and are normalized to a common maximum.}
\end{figure}

The angular radiation distributions reveal corresponding differences in transverse electron motion, as shown in Fig.~\ref{fig:angular_distributions}. 
The pure-Gaussian case, as shown in panel (a), exhibits an elongated distribution along $\theta_y$, consistent with preferential electron oscillations along the $y$-polarization direction of the Gaussian pulse. 
For $p=1,m=1$, the parameter $\theta_0$ defines the orientation of the transverse intensity asymmetry and thereby controls the bubble-drift direction. In panels~(b)--(e), the radiation angular distribution broadens preferentially along the direction specified by $\theta_0$, reflecting the drift-enhanced transverse electron motion.
In contrast, the drift-suppressed $p=1,\,m=2$ configuration in panel (f) exhibits a more compact, approximately circular angular distribution around the propagation axis.

For fixed $p$ and $m$, varying the LG orientation $\theta_0$ rotates the interference pattern and thereby changes the preferred directions of bubble drift and electron oscillation.
The direction of preferential broadening of the betatron radiation follows this rotation. 
The principal-axis orientations, determined from the intensity-weighted second moments of the angular distributions in panels~(b)--(e), are approximately $1^\circ$, $35^\circ$, $87^\circ$, and $146^\circ$, respectively, measured counterclockwise from the positive $\theta_x$ axis.
These results demonstrate controllable rotation of the principal axis of the radiation angular distribution, with deviations of up to $11^\circ$ from the imposed LG orientations.
The weaker LG self-term in Eq.~(\ref{eq:vector_interference}) adds a $2m$ azimuthal modulation, $E_{\mathrm{lg}}^2\cos[2m(\theta-\theta_0)]$, which may contribute to these deviations together with the radiation anisotropy associated with the $y$-polarized Gaussian driver and the nonlinear evolution of the laser-plasma interaction.

\section{Bubble drift and electron-beam structure in helical LG and zero-net-OAM configurations}

The zero-net-OAM configuration employed in the preceding sections features an azimuthal envelope $\sqrt{2}\cos(m\theta)$ and is formed by superposing helical components proportional to $e^{+im\theta}$ and $e^{-im\theta}$. 
Their opposite optical OAM cancels, while the transverse intensity remains structured~\cite{AllenPRA1992,YaoAOP2011}. 
The helical LG configuration instead has an envelope $e^{-im\theta}$ and nonzero optical OAM. 
By comparing bubble drift, electron-beam morphology, and transverse electron momentum across the helical LG and zero-net-OAM configurations, we find that both types of configuration can produce directional bubble drift and that structured electron beamlets form during injection in the helical cases with nonzero optical OAM.

\begin{figure}[!htbp]
	\centering
	\includegraphics[width=85mm]{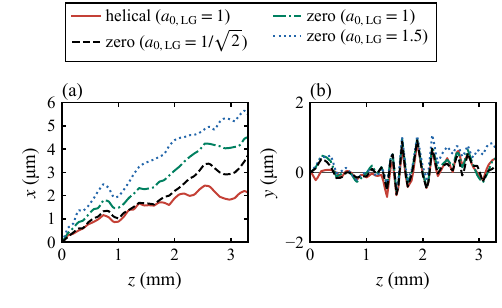}
	\caption{(a) Evolution of the bubble drift along the $x$ direction. (b) Corresponding displacement along the $y$ direction, showing a negligible net offset. 
	Results are shown for the helical LG configuration with $a_{0,\mathrm{LG}}=1$ and the zero-net-OAM configurations with $a_{0,\mathrm{LG}}=1/\sqrt{2}$, $1$, and $1.5$, all with $p=0$ and $m=1$.}
	\label{fig:drift_compact_h_z}
\end{figure}

For the helical LG configuration, 
the transverse electric field of the circularly polarized LG laser is simplified as
$
\tilde{\boldsymbol{E}}_{\mathrm{LG}}
=
E_{\mathrm{lg}}
e^{-im\theta}
e^{i\phi_{\mathrm{LG}}}
\frac{\boldsymbol{{e}}_x+i\sigma_y\boldsymbol{{e}}_y}{\sqrt{2}}.
$
The intensity of the superposed field is determined by
\begin{equation}
	\begin{aligned}
		\left|
		\tilde{\boldsymbol{E}}_{\mathrm{total}}
		\right|^2
		={}&
		\left|
		\tilde{\boldsymbol{E}}_{\mathrm{G}}
		\right|^2
		+
		\left|
		\tilde{\boldsymbol{E}}_{\mathrm{LG}}
		\right|^2
		+
		2\operatorname{Re}
		\left(
		\tilde{\boldsymbol{E}}_{\mathrm{G}}^*
		\cdot
		\tilde{\boldsymbol{E}}_{\mathrm{LG}}
		\right)
		\\
		={}&
		E_{\mathrm{g}}^2
		+
		E_{\mathrm{lg}}^2
		+
		\sqrt{2}E_{\mathrm{g}}E_{\mathrm{lg}}
		\cos(m\theta-\delta_\phi).
	\end{aligned}
	\label{eq:vector_interference_helical}
\end{equation}

The relative phase $\delta_\phi$ is given by Eq.~(\ref{eq:effective_phase_full}). 
The interference term in Eq.~(\ref{eq:vector_interference_helical}) can be decomposed into two orthogonal azimuthal components, $\sqrt{2}E_{\mathrm{g}}E_{\mathrm{lg}}\cos(m\theta)\cos\delta_\phi$ and $\sqrt{2}E_{\mathrm{g}}E_{\mathrm{lg}}\sin(m\theta)\sin\delta_\phi$.
The propagation-dependent relative phase $\delta_\phi$ rotates the helical LG interference pattern, analogous to the Gouy-phase-induced rotation observed for superposed LG modes in free space~\cite{BaumannOE2009}.
In contrast, for the zero-net-OAM configuration, the interference term $2E_{\mathrm{g}}E_{\mathrm{lg}}\cos(m\theta)\cos\delta_\phi$ in Eq.~(\ref{eq:vector_interference}) varies in amplitude and sign while maintaining a fixed azimuthal orientation.
Despite this difference, both configurations exhibit the same preferred direction of bubble drift.
For the right-circular polarization used here, the relative phase $\delta_\phi$ approaches $-\pi p$ in the far-field limit for $m=1$.
The associated dipole-like asymmetry therefore favors $+x$ for $p=0$ and reverses toward $-x$ for $p=1$.
Figure~\ref{fig:drift_compact_h_z} shows that, for both $p=0$, $m=1$ configurations, the bubble acquires a drift along $+x$ while exhibiting weak oscillations along $y$.
The transverse bubble displacement is estimated from the centroid of the electron density deficit, within $r\leq30~\mathrm{\mu m}$ over the full moving window. 
The early-stage oscillations along $y$ may arise from laser self-steepening during nonlinear propagation, which introduces a slight time-dependent asymmetry into the driving field.
The late-stage oscillations are consistent with carrier-envelope-phase effects associated with laser compression~\cite{CowanPRL2009}.

\begin{figure*}[!htbp]
	\centering
	\includegraphics[width=130mm]{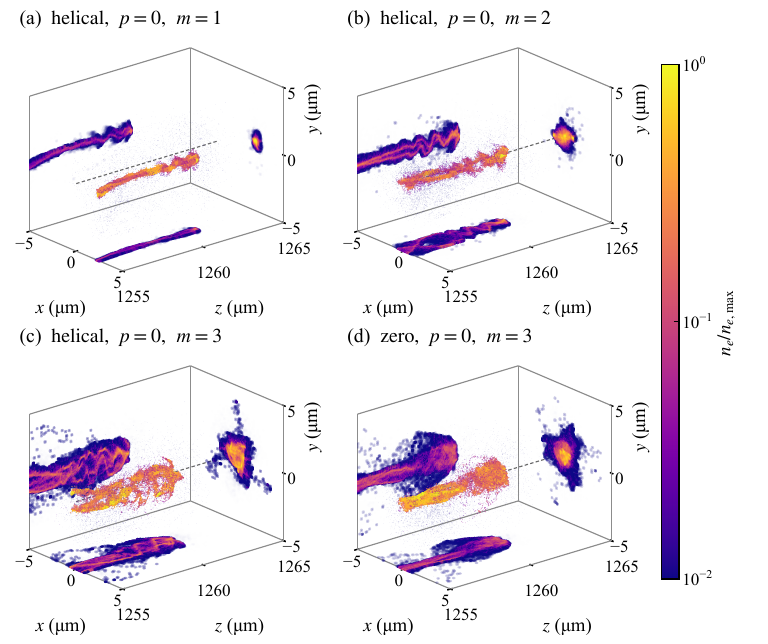}
	\caption{Three-dimensional electron-beam structures for the helical LG and zero-net-OAM configurations. (a)--(c) Electron distributions and their projections onto the three coordinate planes for the helical modes with $p=0$ and $m=1$, $2$, and $3$, respectively, showing mode-dependent beamlet formation. (d) Corresponding electron distribution for the 	zero-net-OAM configuration with $p=0$ and $m=3$. }
	\label{fig:3d_compact}
\end{figure*}

\begin{figure*}[!htbp]
	\centering
	\includegraphics[width=155mm]{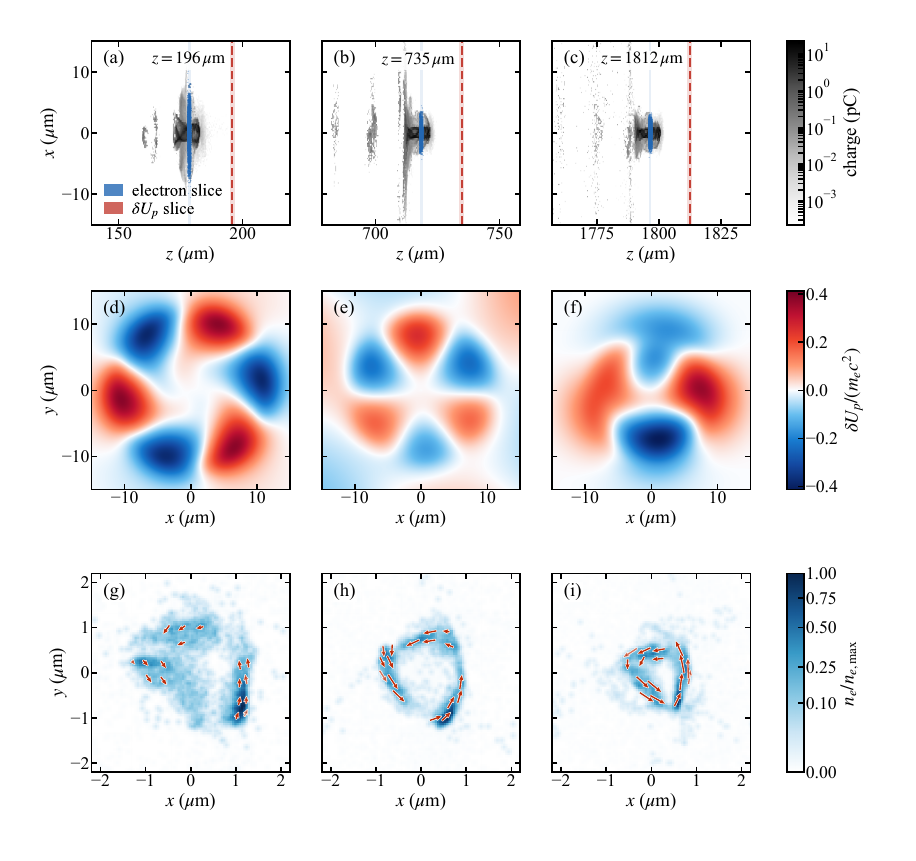}
	\caption{Evolution of the transverse electron dynamics for the helical LG configuration with $p=0$ and $m=3$. (a)--(c) Injected-electron distributions at laser propagation distances of $196\,\mu\mathrm{m}$, $735\,\mu\mathrm{m}$, and $1812\,\mu\mathrm{m}$, respectively. The red dashed lines mark the longitudinal center of the laser envelope. 
	(d)--(f) Non-axisymmetric components of the ponderomotive potential, $\delta U_p$, at the laser-envelope center, corresponding to the red slices in (a)--(c).
	(g)--(i) Transverse electron distributions within a $1\,\mu\mathrm{m}$-thick slice at the front of the bubble-injected bunch, corresponding to the blue slices in (a)--(c). The electron densities in (g)--(i) are individually normalized to their respective maxima. The arrows indicate the direction of the electron transverse momentum.}
	\label{fig:oam_diagnostic}
\end{figure*}

As shown in Fig.~\ref{fig:drift_compact_h_z}(a), the helical LG and zero-net-OAM configurations exhibit similar trends in directional bubble drift along $x$. In particular, the bubble-centroid trajectories for the helical case with $a_{0,\mathrm{LG}}=1$ and the zero-net-OAM case with $a_{0,\mathrm{LG}}=1/\sqrt{2}$ agree closely during the early stage of propagation.
For a given LG field amplitude, the coefficient of the $x$-directed dipolar interference term is $2E_{\mathrm{g}}E_{\mathrm{lg}}$ in the zero-net-OAM case and $\sqrt{2}E_{\mathrm{g}}E_{\mathrm{lg}}$ in the helical case. The factor of $1/\sqrt{2}$ in the LG amplitude of the zero-net-OAM case compensates for the larger interference prefactor, giving comparable $x$-directed intensity asymmetries and accounting for the close agreement early in propagation. At later propagation distances, the zero-net-OAM case develops a larger $x$ displacement. This difference may be related to the evolution of the quadrupolar component of the LG self-term, $E_{\mathrm{lg}}^2\cos(2\theta)$, and to laser--plasma instabilities.
Increasing $a_{0,\mathrm{LG}}$ strengthens the dipole-like intensity modulation because the interference term scales linearly with the LG field amplitude at fixed Gaussian field and relative phase. Consistent with this trend, larger $a_{0,\mathrm{LG}}$ values yield larger bubble drifts along $x$.
These results indicate that the magnitude of the directional bubble drift is closely related to the strength of the interference-induced transverse intensity asymmetry.
Comparable dipolar asymmetries produce similar early-stage drift in the two configurations, regardless of whether the LG pulse carries net optical OAM.

For $m>1$, the azimuthal interference pattern has no dipole component, so directional bubble drift is suppressed even though substantial local transverse modulation persists. 
During propagation in plasma, the dominant
azimuthal modulation rotates in the helical
LG configurations, whereas the zero-net-OAM
configuration exhibits approximately fixed
directions with changes in the amplitude
and sign of the modulation.
Figure~\ref{fig:3d_compact} shows the three-dimensional distributions of the front portion of the injected electron bunches and their projections onto three orthogonal planes at the same instant. For the helical LG configurations with $p=0$, panels~(a)--(c) show a single displaced beam for $m=1$, two intertwined beamlets for $m=2$, and three intertwined beamlets for $m=3$. The corresponding electron transverse centroids $(\langle x\rangle,\langle y\rangle)$ are $(+2.08,+0.22)$, $(-0.01,-0.07)$, and $(+0.03,-0.12)\,\mu\mathrm{m}$, respectively. Thus, the pronounced beamlet structure in the $m=2$ and $m=3$ helical cases coexists with little overall transverse displacement. In the zero-net-OAM case with $p=0$ and $m=3$, the injected electrons form a single bunch, as shown in panel~(d). The two configurations, which differ in net optical OAM, are visually distinguishable by the morphology of the injected electron beams.

As shown in Figs.~\ref{fig:3d_compact}(b) and (c), among the helical LG configurations with suppressed directional bubble drift, the $m=3$ case exhibits more pronounced winding of the electron beamlets than the $m=2$ case. We therefore use the $p=0$, $m=3$ case to examine how the transverse structure and momentum distribution of the injected electrons evolve alongside the azimuthal modulation of the laser ponderomotive potential. We compare these quantities at propagation distances of $196$, $735$, and $1812\,\mu\mathrm{m}$, as shown in Fig.~\ref{fig:oam_diagnostic}.
Electrons satisfying $p_z/(m_ec)>100$ and $r<15~\mu\mathrm{m}$
at a propagation distance of $735~\mu\mathrm{m}$ are tracked
backward and forward in time using their particle IDs.
Panels (a)--(c) show the corresponding distributions of the injected electrons over the full window. The dashed line indicates the longitudinal center of the laser envelope.
Panels (d)--(f) show the non-axisymmetric component of the laser-envelope ponderomotive potential in the transverse plane at the center of the laser envelope,
\begin{equation}
	\delta U_p(r,\theta)
	=
	U_p(r,\theta)
	-
	\left\langle U_p(r,\theta) \right\rangle_{\theta},
	\label{eq:ponderomotive_potential_residual}
\end{equation}
where we use the cycle-averaged relativistic ponderomotive potential~\cite{EsareyRMP2009},
$
	U_p
	=
	m_e c^2
	\left(
	\sqrt{
		1+
		\frac{1}{2}
		\left|
		\frac{e\widetilde{\mathbf{E}}_{\perp}}
		{m_e c\omega_0}
		\right|^2
	}
	-1
	\right)$
and $\widetilde{\mathbf{E}}_{\perp}$ denotes the complex envelope of the transverse laser field.
At the early stage, $\delta U_p$ exhibits a hexapole-like structure consistent with the $m=3$ Gaussian--LG interference pattern. 
During propagation in plasma, its amplitude decreases,
consistent with laser depletion and pulse
evolution~\cite{LuPRSTAB2007}, while its transverse
orientation rotates.
Nonlinear propagation in underdense plasma can reshape the transverse structure of relativistic optical vortices~\cite{JuPRE2016}. At later propagation distances, the residual ponderomotive potential develops a quadrupole-like pattern, as shown in Fig.~\ref{fig:oam_diagnostic}(f).
Panels (g)--(i) show the transverse electron distributions
within slices of $1~\mu\mathrm{m}$ thickness along $z$.
Despite the suppression of directional bubble drift and
the weakening of the initial hexapolar modulation,
the electrons exhibit a hollow triangular profile with
counterclockwise circulation of their transverse momenta.
This circulation is consistent with OAM-related electron motion and motivates further investigation into the formation and control of structured electron beams in LWFA.

Directional bubble drift occurs in both helical LG and zero-net-OAM configurations, with larger displacements associated with stronger dipole-like asymmetries in the transverse laser intensity.
When directional drift is suppressed, structured electron beamlets can form in the presence of nonzero optical OAM.
The observation that directional bubble drift does not require net optical OAM has important implications for the experimental implementation of the proposed scheme.
Precisely aligning an intense Gaussian driver and a weak, well-defined LG mode coaxially while maintaining their relative phase remains experimentally challenging.
An alternative approach is therefore to directly tailor the transverse intensity distribution of the driving laser.
Deformable mirrors have been employed to modify the driver wavefront and focal intensity distribution in LWFA experiments~\cite{OumbarekEspinosSciRep2023,HeNatCommun2015}.
Such wavefront shaping could provide a means of experimentally testing whether an imposed dipole-like intensity asymmetry induces directional bubble drift and modifies the yield and angular distribution of betatron radiation.

\section{Conclusion}

We employ quasi-three-dimensional particle-in-cell simulations to demonstrate that a weak LG pulse, coherently superposed on an intense Gaussian driver, can control bubble displacement and betatron radiation through the resulting transverse interference pattern. In the configuration producing a pronounced dipole-like intensity asymmetry, directional bubble drift is accompanied by off-axis electron injection and larger transverse oscillations, together with an increased photon yield and a harder radiation spectrum. Varying the LG mode and its azimuthal orientation modifies the bubble trajectory and radiation angular distribution, while the Gaussian driver sustains the main wakefield.
Comparisons between helical LG and zero-net-OAM configurations indicate that directional bubble drift is primarily associated with the dipole-like transverse intensity asymmetry generated by interference and does not require net optical OAM.
Meanwhile, the observed intertwined electron beamlets and their azimuthally correlated transverse momenta provide signatures suggestive of OAM-related electron motion. These findings provide an all-optical approach to tailoring electron-beam structure and the yield, spectrum, and angular distribution of betatron radiation, with potential relevance to compact, tunable X-ray sources.

\section*{Acknowledgments}
This work was supported by the National Key R\&D Program of China (Grant No. 2025YFF0515000),the Strategic Priority Research Program of the Chinese Academy of Sciences (Grant No. XDB0890200),  the National Natural Science Foundation of China (Grant Nos. 12388102, 12225411, 12474349, 12675317, and 12622519), the CAS Project for Young Scientists in Basic Research (Grant No. YSBR060), the CAS Youth Innovation Promotion Association (No. 2022242), and the New Cornerstone Science Foundation through the XPLORER PRIZE.

\section*{Author Declarations}

\subsection*{Conflict of Interest}

The authors have no conflicts to disclose.

\subsection*{Author Contributions}

\textbf{Qiaokai Chen:} Investigation;Formal analysis; Software;Visualization; Writing -- original draft.
\textbf{Jia Wang:} Methodology;Conceptualization;Supervision;Writing -- review \& editing.
\textbf{Song Li:} Supervision;Writing -- review \& editing;Funding acquisition.
\textbf{Gaojie Zeng:} Supervision;Writing -- review \& editing.
\textbf{Hai Jiang:} Supervision.
\textbf{Kangnan Jiang:} Supervision.
\textbf{Hao Wang:} Supervision.
\textbf{Shixia Luan:} Supervision.
\textbf{Ke Feng:} Supervision.
\textbf{Wentao Wang:} Supervision;Writing -- review \& editing;Funding acquisition.

\section*{Data Availability}

The data that support the findings of this study are available from the corresponding authors upon reasonable request.

\section*{References}
\input{main_mre_references.tex}
\end{document}

%% file: main_mre_references.tex
\providecommand{\noopsort}[1]{}